\documentclass[11pt,a4paper]{article}
\usepackage[utf8]{inputenc}
\usepackage[T1]{fontenc}
\usepackage{lmodern}
\usepackage[margin=1in]{geometry}
\usepackage{amsmath,amssymb,amsfonts}
\usepackage{graphicx}
\usepackage{subfig}
\usepackage{booktabs,array,tabularx,longtable}
\usepackage[authoryear,round]{natbib}
\usepackage[colorlinks,linkcolor=blue,citecolor=blue,urlcolor=blue]{hyperref}
\hypersetup{pdftitle={Shared core, local voices: scientific sourcing across multilingual Wikipedia},pdfauthor={Arie Stoliarsky, Rona Aviram, Teddy Lazebnik}}
\title{Shared core, local voices: scientific sourcing across multilingual Wikipedia}
\author{%
  Arie Stoliarsky\textsuperscript{1},
  Rona Aviram\textsuperscript{2}, and
  Teddy Lazebnik\textsuperscript{1,3,*}\\[8pt]
  \parbox{0.94\textwidth}{\centering\small \textsuperscript{1}Department of Information Systems, University of Haifa, Haifa, Israel}\\
  \parbox{0.94\textwidth}{\centering\small \textsuperscript{2}Department of Communication Studies, Ben-Gurion University of the Negev, Beer Sheva, Israel}\\
  \parbox{0.94\textwidth}{\centering\small \textsuperscript{3}Department of Computing, School of Engineering, J\"{o}nk\"{o}ping University, J\"{o}nk\"{o}ping, Sweden}
}
\date{}

\begin{document}
\maketitle
\begin{center}\small Corresponding author: Teddy Lazebnik (\href{mailto:teddy.lazebnik@ju.se}{teddy.lazebnik@ju.se})\end{center}
\begin{abstract}
Wikipedia is a major venue of public science communication, written collaboratively by separate language communities. When these communities cover the same topics, do they ground them in the same science, and whose science do they make visible? We analyzed 92,656 articles shared by the English, German, French, Russian, Japanese, and Hebrew editions, matching their references to OpenAlex. Structurally, the editions were similar and echoed common citation practices of academic disciplines: all drew mainly on research articles, universities, US research, and a few prestigious venues. In content, they differed: English Wikipedia had the largest, most highly cited reference base, each edition cited substantial unique scholarship, and all five non-English editions disproportionately favored research from their corresponding countries relative to their overall reference share. Environmental studies were the most widely cited works across country articles. Our findings show that multilingual Wikipedia editions share a common architecture of scientific authority while filtering partly different science through linguistic, geographic, and institutional lenses.
\end{abstract}

\section{Introduction}
Wikipedia is an online collaborative encyclopedia, whose content, norms and references are openly created and revised by a global community of editors. Its academic references connect encyclopedic accounts to scientific activity and provide a record of which research is made visible and selected as authoritative to the broader public, as well as increasingly within academic teaching and research \citep{Benjakob2023CRISPR, Malik2025, Nicholson2021, YangColavizza2022ScienceMap}. Because its software and content are openly licensed, Wikipedia can be replicated and adapted: it is not a single encyclopedia translated into different languages, but a collection of separately developed language editions, maintained by partially overlapping knowledge communities that differ systematically in coverage, depth, editorial practices, and cultural orientation \citep{Johnson2022, MiquelRibe2018, Roy2022, Samoilenko2016}. Such differences affect which forms of expertise and authority become visible to readers in different linguistic communities \citep{Fu2024, Kim2016, Konig2013, Rijshouwer2023, Areia2026, SavchenkoFreedman2026, CamposCastillo2025}.

Wikipedia's openly available data enable large-scale computational research, including extraction of citations and their linkage to persistent scholarly identifiers \citep{ArroyoMachado2022, Schroeder2015, SinghWestColavizza2021}. Multilingual studies have subsequently shown notable differences across language editions in reference volume and composition \citep{Kokash2026, Lewoniewski2017, Lewoniewski2023, Areia2026}. Complementing this, research on Wikipedia's scholarly sourcing has shown that its scientific references are unevenly distributed across disciplines and source types, with particularly strong representation of STEM fields and prominent academic venues \citep{Nicholson2021, YangColavizza2022ScienceMap}. Together, these works highlight that Wikipedia's scientific references are selective rather than neutral reflections of available literature.

Science communication has increasingly been studied through scientometrics - the quantitative analysis of scholarly literature and its circulation. Traditionally focused on academic impact through journal articles, citations, and institutional affiliations, the field has been transformed by large-scale bibliographic databases \citep{LazebnikRosenfeld2024LLM}. OpenAlex is one such database, which combines works, authors, institutions, sources, topics, open-access status, and citation relations in a single open system, facilitating analyses connecting bibliometric, geographic, institutional, and disciplinary dimensions \citep{Priem2022OpenAlex}. Wikipedia has itself become an established object of scholarly research \citep[e.g.,][]{Mesgari2015, Schroeder2015}. Mapping its scholarly sources offers a window into disciplinary structures and knowledge gatekeeping, showing which research gains visibility beyond academia \citep{Nicholson2021, YangColavizza2022ScienceMap}. It also raises questions about how data infrastructures shape understandings of research performance \citep{KochlingKruger2026, Flyverbom2024}.

As a growing body of literature establishes substantial linguistic differences in Wikipedia's coverage and citation practices, an important question becomes the provenance of the scholarly authority, which can be determined across comparable articles \citep{SavchenkoLazebnik2022}. Grounding references in structured databases such as OpenAlex provides a shared reference framework for tracing and comparing the scholarly provenance of authority across articles, while reducing ambiguity from inconsistent citation practices, template variations, and editorial changes by contributors or bots \citep{azeroual2020inspect, Zagovora2022}. These questions are particularly relevant when Wikipedia is treated not simply as an encyclopedia, but as a public-facing knowledge infrastructure through which different scientific communities become visible.

From a science communication perspective, Wikipedia is therefore not a neutral window onto science but a participant in its co-production \citep{Jasanoff2004}: in deciding which studies, venues, institutions, and research systems to present as authoritative, each language community helps shape what counts as established knowledge for its readers. Science communication research has long examined how scientific knowledge is selected, framed, and stabilized as it moves from specialist to public arenas, particularly when that knowledge is complex, evolving, or uncertain. Multilingual Wikipedia offers an unusual opportunity to study this selection comparatively: because many articles exist in several editions, different communities can be observed communicating the same topics in parallel. This allows us to ask whether language editions that cover the same topics ground them in the same science, and whose science each edition makes visible.

Based on a publicly available multilingual dataset of Wikipedia academic references \citep{Stoliarsky2026}, we analyze 92,656 Wikipedia articles shared across six language editions (English, German, French, Russian, Japanese, Hebrew) enriched with OpenAlex metadata on works, citations, open access, research fields, institutions, publishers, and affiliations. Using this data, we address three questions: First, how do language editions differ in volume, share of academic references, citation impact, and openness? Second, how are academic and commercial research communities represented across languages and disciplines? Third, to what extent do editions exhibit language-local geographic preferences in their cited scholarship? Our findings show how a collaborative, multilingual knowledge platform selects scientific evidence, and how that selection differs between linguistic and cultural communities.

\section{Methods and Materials}
\begin{figure}[htbp]
  \centering
  \includegraphics[width=\textwidth]{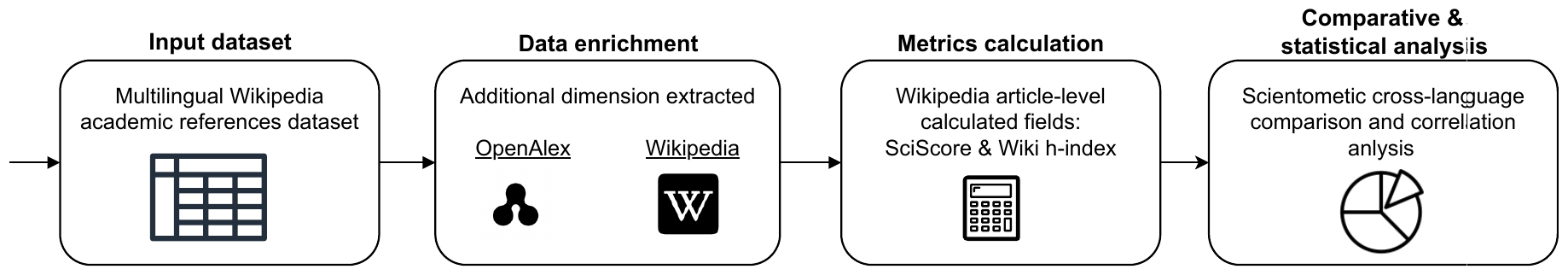}
  \caption{A schematic view of the analytical process.}
  \label{fig:workflow}
\end{figure}

First, the reference dataset \citep{Stoliarsky2026} was enriched with bibliographic, disciplinary, institutional, geographic, open-access, and Wikipedia-category metadata; article-level bibliometric measures (see below) were then derived; finally, cross-language comparative and statistical analyses characterized sourcing patterns across the six editions. Figure~\ref{fig:workflow} provides a schematic view of the analytical process. Throughout the manuscript, we use Wikipedia-, OpenAlex-, and bibliometric-specific terminology; a complete glossary of these terms is provided in the supplementary material.

\subsection{Data}
This study utilized a multilingual dataset of Wikipedia academic references \citep{Stoliarsky2026}, containing 92,656 articles shared across six languages: English, French, German, Russian, Japanese, and Hebrew. These editions span four writing systems: Latin (English, German, French), Cyrillic (Russian), Hebrew, and Japanese. Each reference was matched to OpenAlex records; the dataset preserves both matched and unmatched templates, enabling analysis of citation completeness. For original data collection procedures, see \citet{Stoliarsky2026}. The dataset was enriched with OpenAlex entity metadata and Wikipedia Vital Articles classifications; full enrichment procedures are described in the supplementary material.

OpenAlex organizes scholarly works through a four-level topical hierarchy comprising Domains, Fields, Subfields, and Topics \citep{OpenAlexDomains2026, OpenAlexFields2026}. We used the Domain and Field levels for broad disciplinary patterns (Life Sciences, Physical Sciences, Social Sciences, Health Sciences; 26 fields total). Although Subfield and Topic metadata were retained, they were not used as primary analytical units.

Moreover, we retrieved open access (OA) information for matched works from OpenAlex. Specifically, we extracted the work-level OA status (whether a work is openly accessible), OA route (the mechanism of openness, e.g., gold, green, hybrid), and best OA location (the most accessible URL for the full text). This annotation allowed us to compare the use of OA and non-OA scientific literature across Wikipedia language editions, OpenAlex disciplines, Wikipedia topical categories, and institutional contexts.

Lastly, we retrieved Wikipedia category information via the MediaWiki API. The native category graph varies substantially across language editions and lacks standardization. To enable cross-language topical clustering, articles were mapped to a standardized fourth-level hierarchy from the English Wikipedia Vital Articles, Level 4 framework \citep{wikipedia_vital_articles_level4}. This community-maintained structure organizes approximately 10,000 foundational articles into a hierarchical set of broad topical areas and has been implemented in the WikiVitals and Hierarchical WikiVitals datasets \citep{WikiVitals2021, Plaud2024HierarchicalWikiVitals}. Eleven top-level categories used in this study are People, History, Geography, Arts, Philosophy and Religion, Everyday Life, Society and Social Sciences, Biological and Health Sciences, Physical Sciences, Technology, and Mathematics. For each article in the multilingual pool, category links retrieved from the MediaWiki API were mapped to the corresponding Vital Articles category path. This provides a Wikipedia-native topical dimension that complements the Domain--Field classification of cited scholarly works derived from OpenAlex. The complete list of Wikipedia categories and the article-to-category mapping procedure are reported in the supplementary material.

\subsection{SciScore and article-level \texorpdfstring{$h$}{h}-index}
To quantify the share of academic sources among an article's references, we adopted the SciScore metric: the ratio of academic to total references in a given article, determined by counting references that contain persistent identifiers such as DOIs or PMIDs \citep{Benjakob2022Covid}. The metric takes the following form, for a page $p$,
\begin{equation}
  \text{SciScore}(p) :=
  \frac{\#\{\text{references in } p \text{ with DOI/PMID}\}}
       {\#\{\text{all references in } p\}},
  \label{eq:sciscore}
\end{equation}
yielding a score between 0 and 1, where higher values indicate a greater share of academic sources \citep{Benjakob2022Covid, Kokash2026}.

We computed SciScores for each article in the multilingual pool by scanning its reference templates for such document identifiers, using the parsed template fields from the dataset pipeline. This provided a page-level indicator which we later compared across languages, STEM fields, and Wikipedia categories.

We also adapted the $h$-index, originally proposed by Jorge E.\ Hirsch to quantify an author's cumulative scientific impact \citep{Hirsch2005, RosenfeldAlexiMushievLazebnik2025} to the level of individual Wikipedia articles. For any given Wikipedia article, the set of scholarly works it cites that are linked to OpenAlex records along with the citation counts associated with those works are collected. The cited works are then sorted in descending order of their citation count and the article's $h$-index $h_p$ is defined as the largest integer such that the article cites at least $h_p$ works that have each received at least $h_p$ citations:
\begin{equation}
  \begin{aligned}
    h_p = \max\Bigl\{h :\; &\text{the article cites at least } h \text{ works}\\
    &\text{with } \ge h \text{ citations each}\Bigr\}.
  \end{aligned}
  \label{eq:wikih}
\end{equation}
This page-level $h$-index, termed herein \emph{Wiki-$h$-index}, captures how an article distributes attention across more and less cited publications, complementing SciScore by distinguishing between articles that rely on few highly cited works and those that draw on a broader range of moderately cited research.

\subsection{Statistical analysis}
Analyses followed the order presented in the Results: First, cross-language differences in corpus size and reference composition were characterized using descriptive statistics, including totals, means, standard deviations, counts, and proportions. The composition of OpenAlex-linked scholarly references was similarly examined, with cross-language distributions and co-occurrence represented as heatmaps. Scholarly orientation and citation impact were summarized using the SciScore and page Wiki-$h$-index measures defined above, with group means and standard deviations reported across Wikipedia categories and OpenAlex research classifications.

Differences in page $h$-index among language editions were evaluated within each OpenAlex domain using the Kruskal--Wallis test \citep{KruskalWallis1952}, followed by Dunn's pairwise post-hoc test \citep{Dunn1964} with false-discovery-rate correction \citep{BenjaminiHochberg1995}. Pairwise co-occurrence of OpenAlex works between language editions was tested against independence using chi-squared tests \citep{Pearson1900}, with Bonferroni correction for the 15 pairwise comparisons. These results are provided in the supplementary material.

For open-access status, independence between language edition and OA classification was assessed with Pearson's chi-squared test \citep{Pearson1900}. Since statistical significance can be amplified by large sample sizes, Cram\'{e}r's $V$ was calculated to quantify the strength of association \citep{Cramer1946}. Geographic, institutional, disciplinary, publication-venue, and publisher patterns were evaluated using counts, proportions, rankings, and grouped distributions.

\section{Results}

\subsection{Corpus and reference composition}
Table~\ref{tab:corpus} summarizes key characteristics of the multilingual article pool and template corpus used in the analysis.

\begin{table}[htbp]
  \centering
  \caption{Characteristics of the multilingual article pool ($N = 92{,}656$ aligned topics) and reference-template corpus by language edition. $^*$Per-article means, with standard deviations in parentheses, are computed over articles with at least one extracted template in each edition.}
  \label{tab:corpus}
  \resizebox{\textwidth}{!}{%
  \begin{tabular}{lcccccccc}
    \toprule
    Edition & Total size (MB) & Total words & Total templates & Refs per article$^*$ & Unique templates per article$^*$ & Size in bytes$^*$ & Word count per article$^*$ & Token count per article$^*$ \\
    \midrule
    de & 1,493.6 & 136,135,368 & 1,709,084 & 18.4 (46.6) & 6.9 (7.9) & 17,172 (26,995.5) & 1,565 (2,590.0) & 1,960 (3,065.3) \\
    en & 3,402.2 & 238,484,979 & 7,700,449 & 83.1 (128.0) & 18.1 (12.3) & 37,198 (45,999.8) & 2,607 (3,043.0) & 4,077 (4,770.6) \\
    fr & 1,823.9 & 153,758,549 & 5,009,051 & 54.1 (107.0) & 13.5 (9.9) & 20,350 (33,864.4) & 1,716 (2,905.7) & 2,431 (3,965.4) \\
    he & 927.7 & 60,676,089 & 1,287,123 & 13.9 (39.6) & 4.7 (4.1) & 10,867 (16,808.0) & 711 (1,143.3) & 923 (1,440.0) \\
    ja & 1,397.4 & 20,136,233 & 2,684,286 & 29.0 (76.5) & 8.2 (6.4) & 15,989 (27,861.4) & 230 (441.6) & 536 (906.6) \\
    ru & 2,169.7 & 102,040,733 & 3,155,386 & 34.1 (72.0) & 10.0 (7.0) & 24,834 (40,023.3) & 1,168 (1,920.5) & 1,672 (2,620.2) \\
    \bottomrule
  \end{tabular}%
  }
\end{table}

We first examined the scale and referencing characteristics of the six language editions. English Wikipedia dominated the aligned corpus across most measures: it contained 3,402~MB of content and 238.5 million words, and the highest mean number of references per article (83.1), followed by French (54.1), Russian (34.1), Japanese (29.0), German (18.4), and Hebrew (13.9) (Table~\ref{tab:corpus}).

Reference composition type varied across editions but showed a similar trend overall (Table~\ref{tab:reftypes}). Web sources constituted the majority of referencing templates in every language, ranging from 75.5\% in French to 91.7\% in Hebrew. French Wikipedia showed the highest proportion of book references (17.2\%), while Hebrew the lowest (2.7\%). Journal references constituted a relatively small share in all six editions, reaching their highest proportion in English Wikipedia (9.3\%).

\begin{table}[htbp]
  \centering
  \caption{Reference templates by type in each language edition. Cells give counts and, in parentheses, the share of the edition's templates.}
  \label{tab:reftypes}
  \resizebox{\textwidth}{!}{%
  \begin{tabular}{lcccccc}
    \toprule
    Reference type & de & en & fr & he & ja & ru \\
    \midrule
    Journal & 25,374 (4.5\%) & 332,584 (9.3\%) & 55,497 (5.3\%) & 16,222 (4.6\%) & 50,534 (7.3\%) & 45,212 (4.3\%) \\
    Book & 47,832 (8.5\%) & 420,735 (11.7\%) & 178,387 (17.2\%) & 9,541 (2.7\%) & 80,585 (11.6\%) & 112,448 (10.6\%) \\
    Web & 476,895 (84.7\%) & 2,786,766 (77.5\%) & 783,821 (75.5\%) & 325,659 (91.7\%) & 556,543 (79.9\%) & 891,122 (83.8\%) \\
    Other & 12,608 (2.2\%) & 53,777 (1.5\%) & 19,888 (1.9\%) & 3,720 (1.0\%) & 9,156 (1.3\%) & 14,020 (1.3\%) \\
    \midrule
    Total & 562,709 & 3,593,862 & 1,037,593 & 355,142 & 696,818 & 1,062,802 \\
    \bottomrule
  \end{tabular}%
  }
\end{table}

\subsection{Composition of scientific references}
\begin{figure}[htbp]
  \centering
  \includegraphics[width=0.8\textwidth]{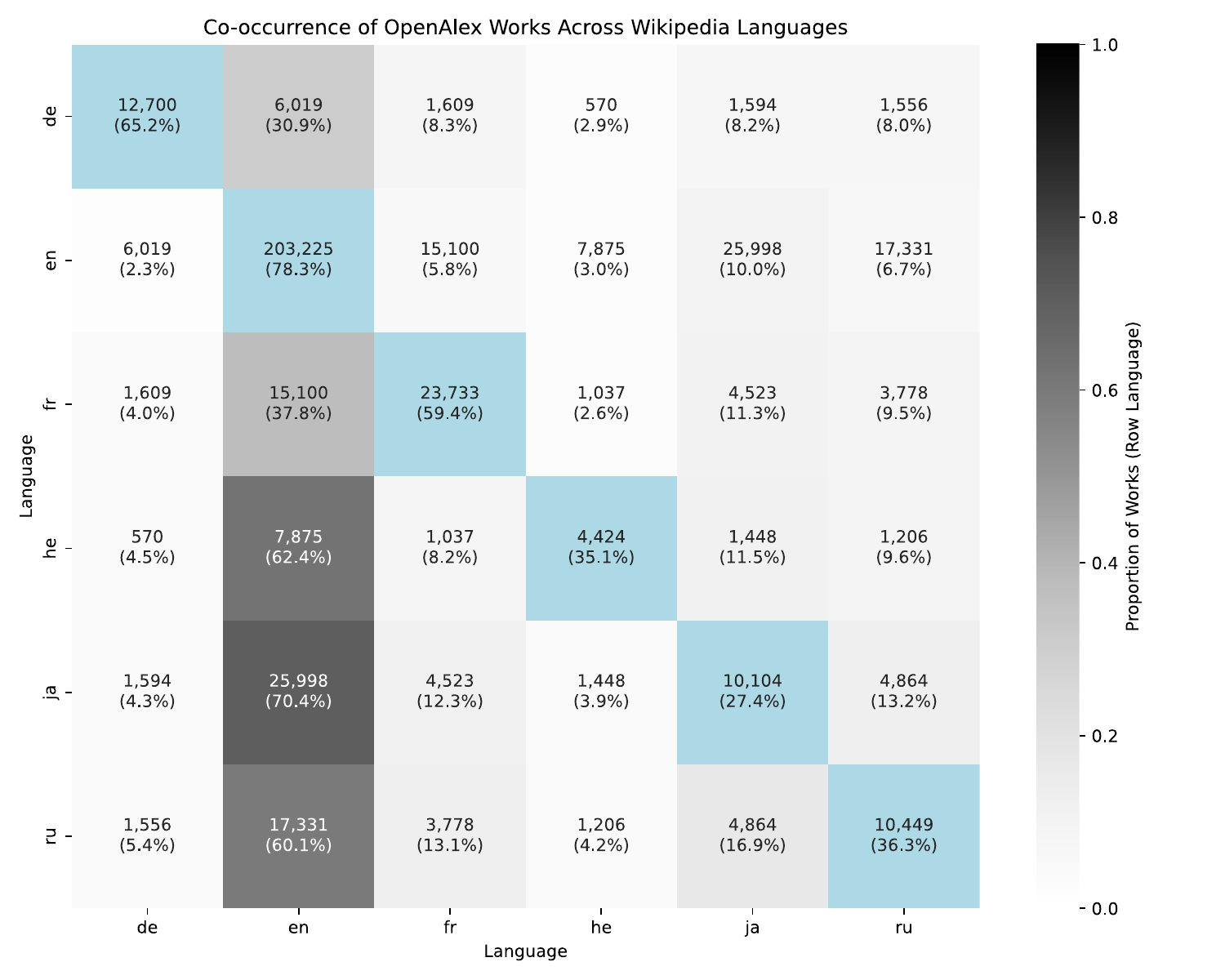}
  \caption{Co-occurrence of OpenAlex-matched works across Wikipedia language editions. Off-diagonal cells show works shared between each pair; diagonal cells (light blue) show works exclusive to a single edition. Percentages are relative to all distinct works in the row's edition. Works cited in more than two editions are counted in each relevant pair.}
  \label{fig:cooccurrence}
\end{figure}

To examine the identity of the referenced works, we next restricted the analysis to references matching works in OpenAlex, yielding a total of 480,569 references, which correspond to 2.23\% of all references in the dataset above and 91.46\% of the journal references. Although the six editions draw from a shared pool of scholarly literature, their overlap was uneven (Figure~\ref{fig:cooccurrence}). English shared the most works with every other edition, as expected given its much larger reference base (259,652 distinct works), whereas overlap among the non-English editions was considerably smaller. Nevertheless, every edition retained a substantial body of exclusive scholarship not cited in any other edition: 78.3\% of English works (203,225), 65.2\% of German (12,700), 59.4\% of French (23,733), 36.3\% of Russian (10,449), 35.1\% of Hebrew (4,424), and 27.4\% of Japanese (10,104). Thus, in line with previous work \citep{Lewoniewski2017, Areia2026}, our findings showed a shared foundation of scholarly works alongside substantial edition-specific sourcing.

\begin{figure}[htbp]
  \centering
  \includegraphics[width=0.85\textwidth]{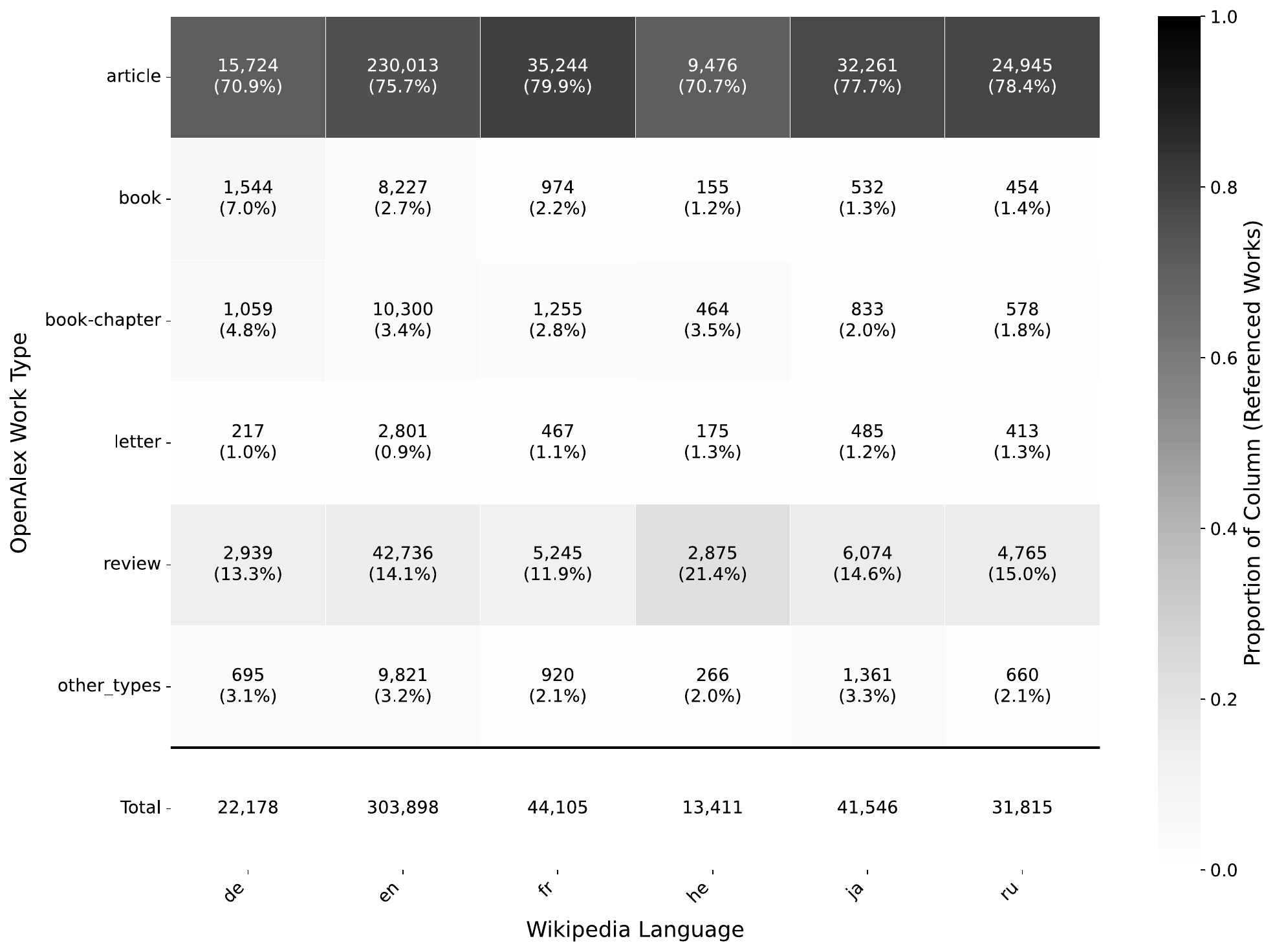}
  \caption{Distribution of distinct OpenAlex-matched works across Wikipedia language editions by work type. Values give distinct works per edition, with column percentages in parentheses.}
  \label{fig:worktypes}
\end{figure}

The metadata supplied by OpenAlex allowed us to further examine the distinct referenced works by function. The proportions were consistent across languages (Figure~\ref{fig:worktypes}). Research articles dominated in all six editions, while reviews formed the second-largest category (Hebrew 21.6\%, French 12.2\%). German Wikipedia used more books and book chapters. This pattern reflects the underlying distribution of scholarly works: OpenAlex contains roughly 154 million articles but only approximately 3.5 million books and 2.8 million reviews.

\begin{figure}[htbp]
  \centering
  \includegraphics[width=0.9\textwidth]{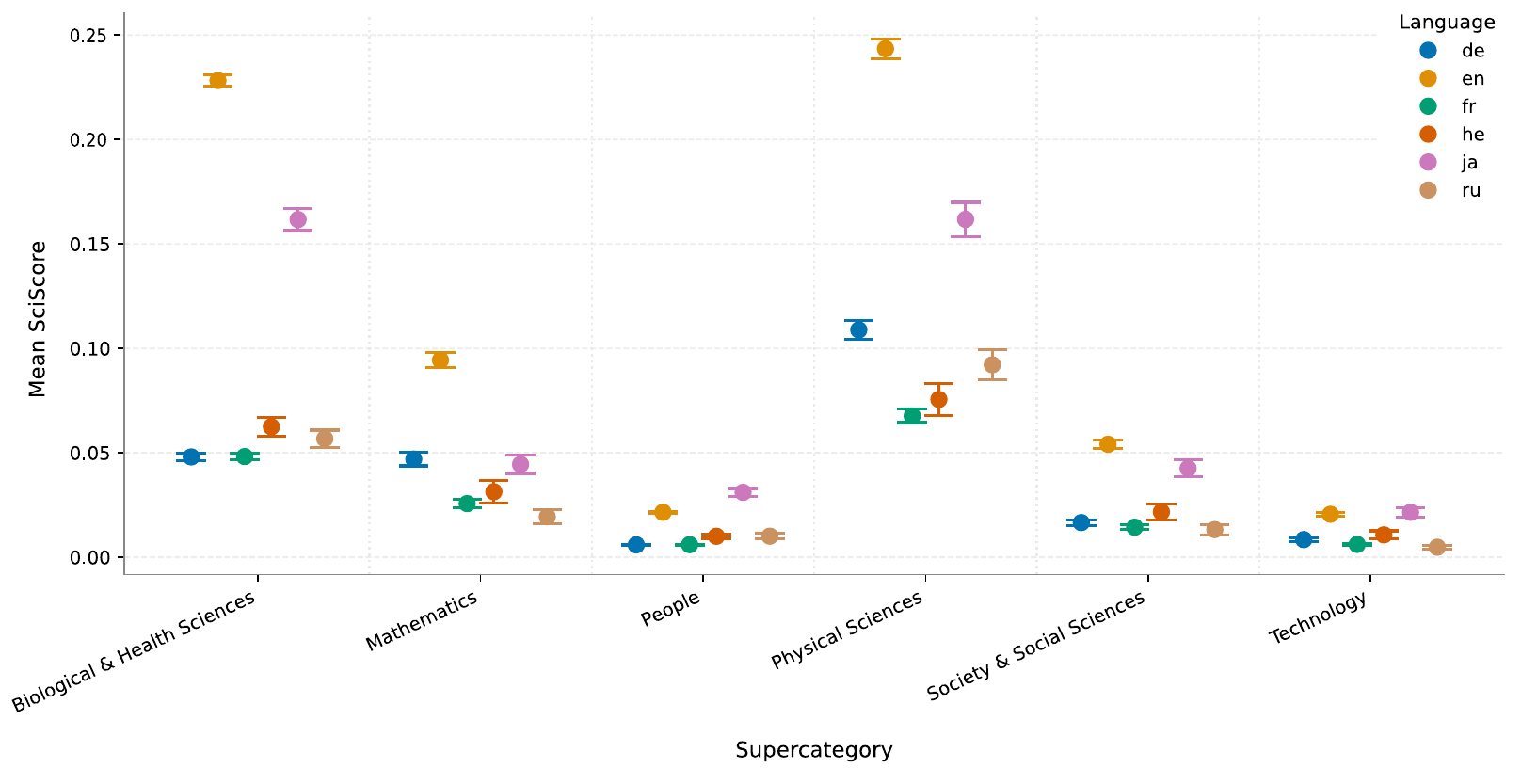}
  \caption{Mean SciScore across Wikipedia language editions for selected Wikipedia article categories. Points indicate the mean SciScore for German (de), English (en), French (fr), Hebrew (he), Japanese (ja), and Russian (ru) articles within each category. Error bars indicate the standard error within each language--category group.}
  \label{fig:sciscore}
\end{figure}

We next compared mean SciScore (share of academic references, see Methods) across six selected Wikipedia topical categories: Biological and Health Sciences, Mathematics, People, Physical Sciences, Society and Social Sciences, and Technology (Figure~\ref{fig:sciscore}). English Wikipedia attained the highest mean SciScore in four of the six categories - Biological and Health Sciences, Physical Sciences, Mathematics, and Society and Social Sciences - with the largest margins in Biological and Health Sciences (0.23 versus 0.16 for the second-ranked edition) and Physical Sciences (0.24 versus 0.16). Japanese Wikipedia emerged as the closest comparator overall and surpassed English in the remaining two categories: People (approximately 0.031 versus 0.022) and Technology (approximately 0.022 versus 0.021). The remaining four editions consistently exhibited lower mean SciScores across most categories. Thus, differences between language editions extended beyond the number of references they contained: articles covering similar broad subject areas also differed substantially in the extent to which their sourcing drew on identifiable scholarly literature.

\begin{figure}[htbp]
  \centering
  \subfloat[]{%
    \includegraphics[width=0.85\textwidth]{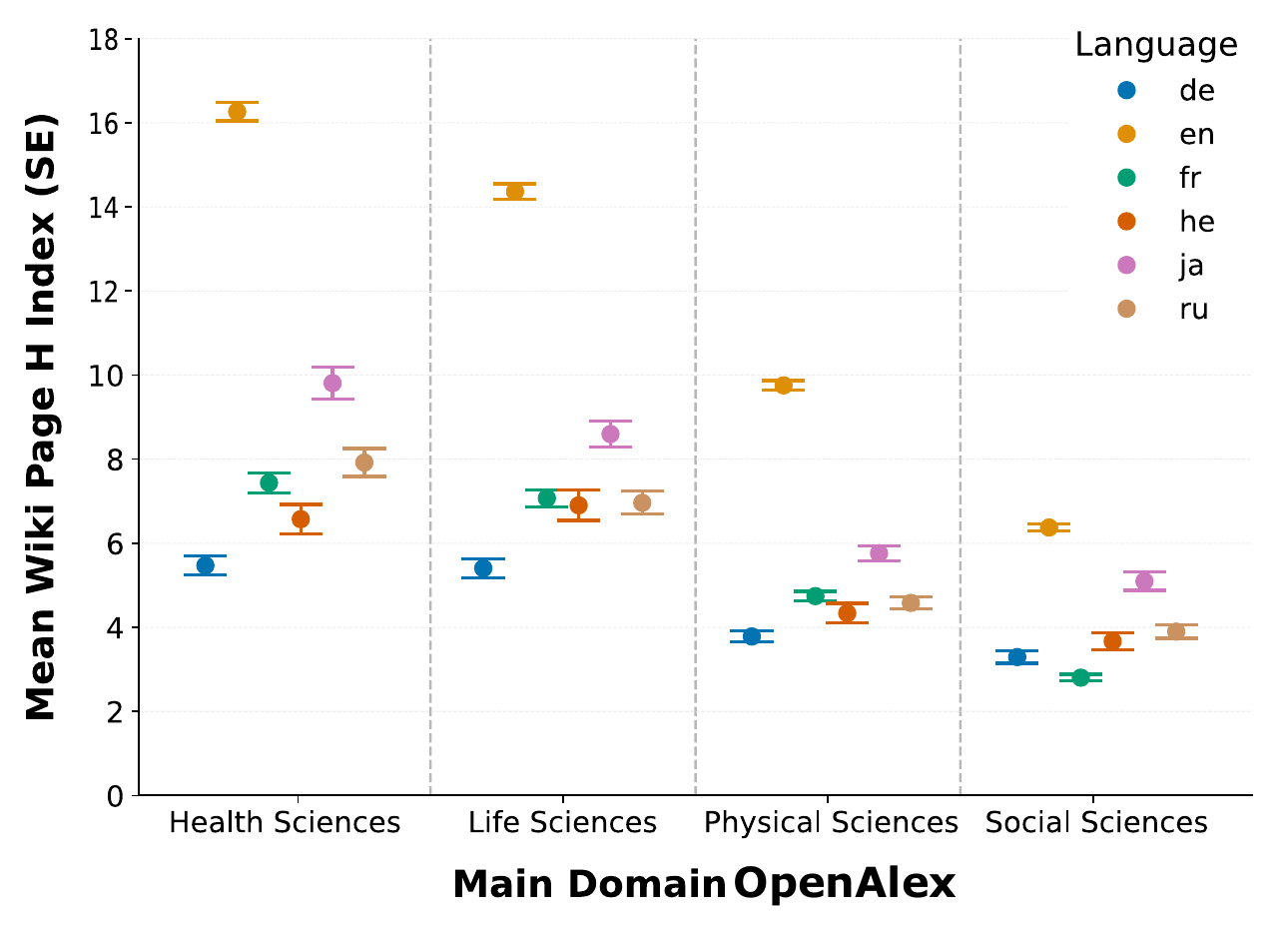}
    \label{fig:hindex-domains}
  }

  \vspace{0.8em}

  \subfloat[]{%
    \includegraphics[width=0.85\textwidth]{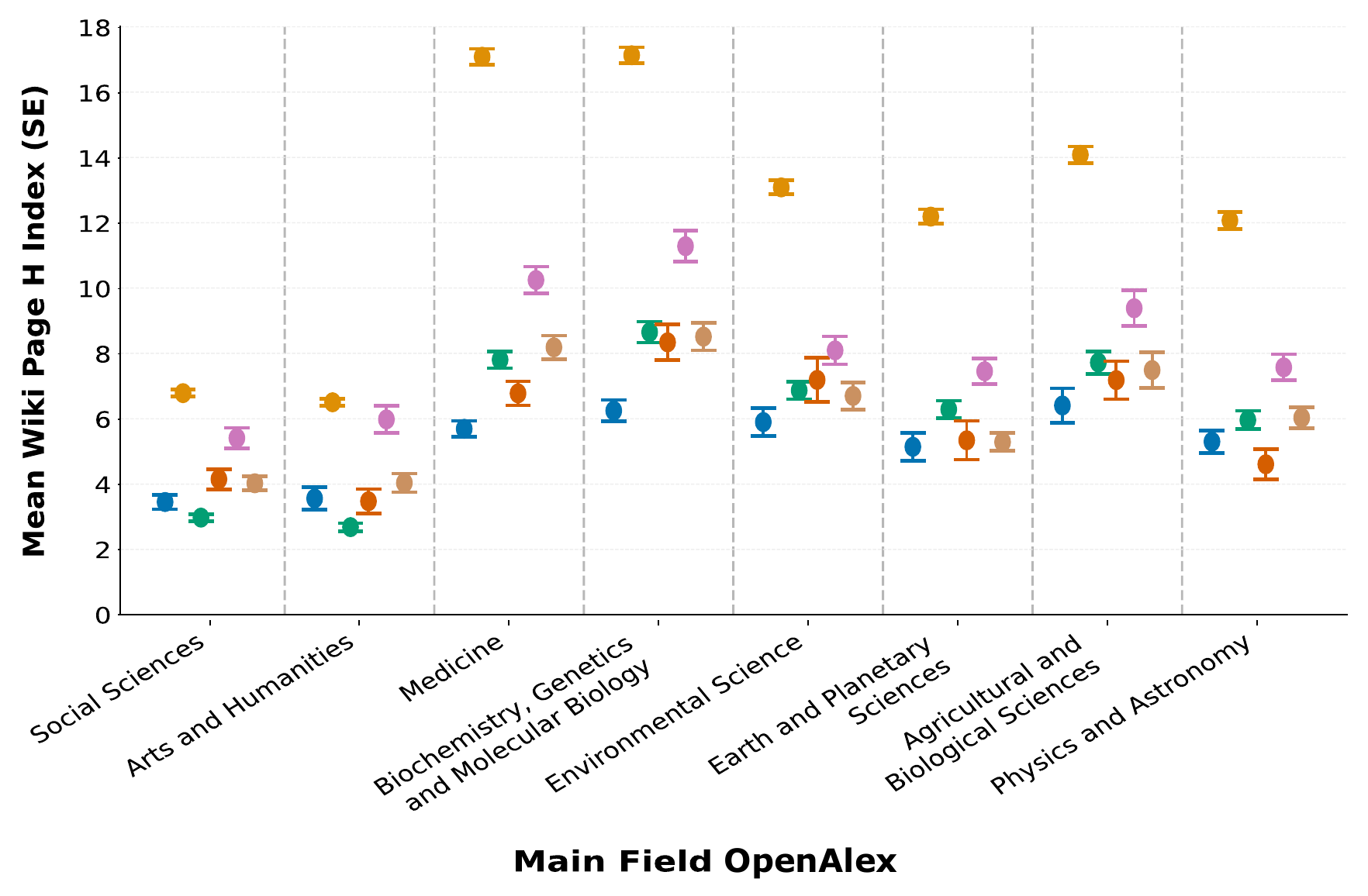}
    \label{fig:hindex-fields}
  }
  \caption{Mean Wikipedia page $h$-index across language editions by OpenAlex research classification. OpenAlex assigns each work a subject hierarchy, in which domains represent the highest level and fields the second level. (a) Mean page $h$-index across the four OpenAlex research domains. (b) Mean page $h$-index across the eight most frequently referenced OpenAlex fields. Points represent language-group means and error bars indicate standard errors.}
  \label{fig:hindex}
\end{figure}

Complementing the SciScore, we assessed citation impact using the Wiki-$h$-index. Figure~\ref{fig:hindex} compares this measure across languages at two levels of the OpenAlex research hierarchy: the four broad research domains and the eight most frequently referenced fields. A consistent hierarchy across both levels was observed, where English Wikipedia had by far the highest mean article $h$-index across the four domains, indicating that its articles not only contained more scholarly references but also drew on larger sets of highly cited publications. Japanese Wikipedia generally occupied the second-highest position. The same pattern persisted at the more specific field level, although the magnitude of the article $h$-index varied across disciplines. The distribution of page $h$-index values within each edition is shown in the supplementary material.

Kruskal--Wallis tests were significant within each OpenAlex domain ($p < .001$), and Dunn's post-hoc comparisons showed that English differed significantly from every other language edition across all four domains (detailed comparisons are available in the supplementary material). Differences among the remaining editions were less uniform and, as such, their relative ordering should be interpreted descriptively rather than as a strict cross-language ranking.

\subsection{Publication venues and publishers}
Across the six editions, references were concentrated across specific publication venues, as a relatively small subset of academic outlets accounted for a large share of referenced works -- 15.17\% of venues accounted for 80\% of all scientific references, followed by a long tail of over 25,000 less frequently referenced sources (see supplementary material). The most frequently represented sources were \emph{Nature} (2.96\%), \emph{Science} (2.24\%), \emph{Proceedings of the National Academy of Sciences} (1.49\%), and \emph{PLOS ONE} (1.01\%). These highly visible scientific venues served as the core of Wikipedia's scholarly reference base, alongside a much broader set of specialized sources.

At the publisher level, a recurring set of major scholarly publishers was represented across the six language editions, together with a substantial long tail of smaller publishers (see supplementary material). Although their relative shares differed between editions, no language corpus was associated with a single dominant publisher. Publisher composition also varied by discipline, with different publishers occupying prominent positions across the leading fields of the four OpenAlex domains (see supplementary material).

\subsection{Most frequently referenced scholarly works}
We also examined the ten references that were most dominant in distinct Wikipedia articles across the six language editions. Repeated citations within the same article were counted once, capturing breadth of article-level reuse rather than citation volume.

Table~\ref{tab:top10_global} displays the ten most widely referenced works aggregated across all language editions (full titles available in the supplementary material). Seven works were cited by at least 100 distinct Wikipedia articles. All were published in the 21st century, the earliest of them in 2009. The top work was \emph{Anthropogenic modification of forests means only 40\% of remaining forests have high ecosystem integrity} \citep{Grantham2020}, which was cited by 135 articles in four of the six editions. Of the articles referencing this work, 71.8\% belonged to English Wikipedia. Environmental sciences topped the ranks.

This aggregated view highlights prominent scientific works, but hides language-specific sourcing patterns revealed in the language-edition breakdowns in the supplementary material. French Wikipedia prominently cited two French-authored climate studies, reflecting the geographic localization pattern discussed in the following sub-section. German Wikipedia's top entries included historically-oriented and German-language scholarship on topics ranging from Soviet history to film music, while Hebrew Wikipedia concentrated heavily on Arts and Humanities sources related to ancient Near Eastern studies. French, Japanese, and Russian editions showed stronger representation of astronomy and physics literature, particularly star and galaxy catalogs.

Further language-specific patterns across a broader set of highly cited works are provided in the supplementary material.

\begin{table}[htbp]
  \centering
  \caption{The ten works referenced by the largest number of distinct Wikipedia articles across the six editions (spanning research articles, reports, and astronomical catalogues). Titles are abbreviated (full titles available in the supplementary material). Academic citations and fields are from OpenAlex; the last column gives the number of referencing articles in each edition.}
  \label{tab:top10_global}
  \resizebox{\textwidth}{!}{%
  \begin{tabular}{clccllcl}
    \toprule
    Rank & Title (abbreviated) & Year & Wikipedia articles & Source & Field & Academic citations & Referencing languages \\
    \midrule
    1 & Forest ecosystem integrity (40\% high integrity) & 2020 & 135 & Nature Comm. & Environmental Science & 475 & EN (97), FR (32), JA (5), RU (1) \\
    2 & French climate types: spatial construction & 2010 & 129 & Cybergeo & Environmental Science & 211 & FR (126), EN (2), RU (1) \\
    3 & Ecoregion approach: protecting half terrestrial realm & 2017 & 128 & BioScience & Environmental Science & 2,481 & EN (119), FR (5), RU (3), HE (2) \\
    4 & APG III: flowering plant classification update & 2009 & 107 & Bot. J. Linnean Soc. & Agricultural/Biological & 4,879 & EN (69), RU (25), JA (10), FR (2), HE (1) \\
    5 & Global Innovation Index 2025 (report) & 2025 & 107 & WIPO & Economics & 8 & EN (106), RU (1) \\
    6 & General catalogue of variable stars (GCVS 5.1) & 2017 & 103 & Astronomy Reports & Physics/Astronomy & 643 & FR (48), JA (38), EN (14), RU (2), DE (1) \\
    7 & Climate change in France (K\"{o}ppen classification) & 2022 & 100 & La M\'{e}t\'{e}orologie & Environmental Science & 16 & FR (100) \\
    8 & GBD 2015: incidence/prevalence/disability & 2016 & 78 & The Lancet & Medicine & 7,455 & EN (61), RU (6), JA (5), HE (4), FR (2) \\
    9 & XHIP: extended HIPPARCOS compilation & 2012 & 73 & Astronomy Letters & Social Sciences & 197 & EN (55), JA (9), RU (6), FR (2), HE (1) \\
    10 & GBD 2015: life expectancy/mortality & 2016 & 73 & The Lancet & Health Professions & 6,743 & FR (47), EN (21), RU (3), DE (2) \\
    \bottomrule
  \end{tabular}%
  }
\end{table}

\subsection{Open-access availability}
We next examined the accessibility of the referenced scholarly literature. Across all six editions, OA works constituted a minority of referenced scholarly material (16.4\%--19.8\%; see supplementary material). Although the pairwise differences in open-access proportions across language editions achieved statistical significance ($\chi^2 = 357.1$, $\text{df} = 5$, $p < .001$), the association was practically negligible ($\text{Cram\'{e}r's } V = 0.029$). Such statistical significance reflects the high power afforded by the large corpus size rather than meaningful variation between languages; the share of open-access works remained consistently low across all editions.

\subsection{Geographic origins}
\begin{figure}[htbp]
  \centering
  \subfloat[German Wikipedia]{%
    \includegraphics[width=0.48\textwidth]{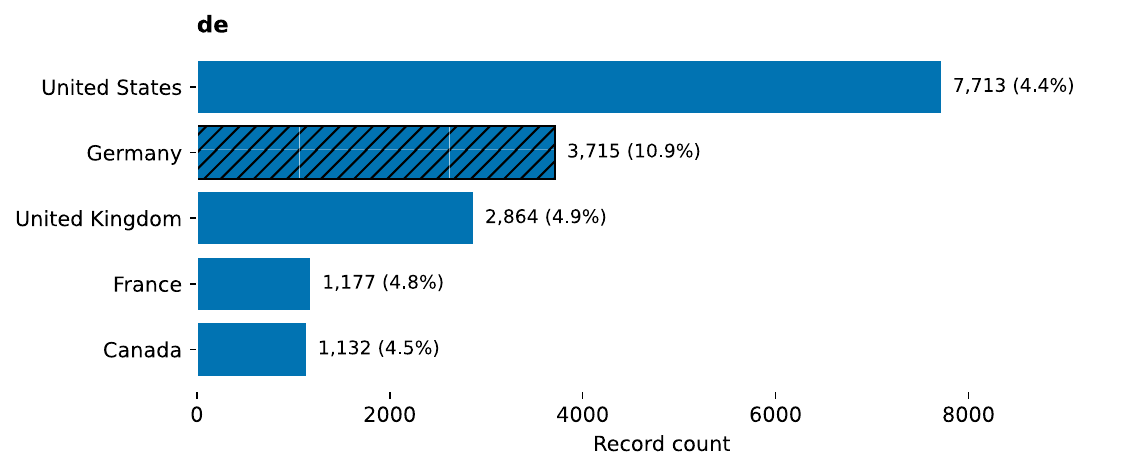}
    \label{fig:author-origin-de}
  }
  \hfill
  \subfloat[English Wikipedia]{%
    \includegraphics[width=0.48\textwidth]{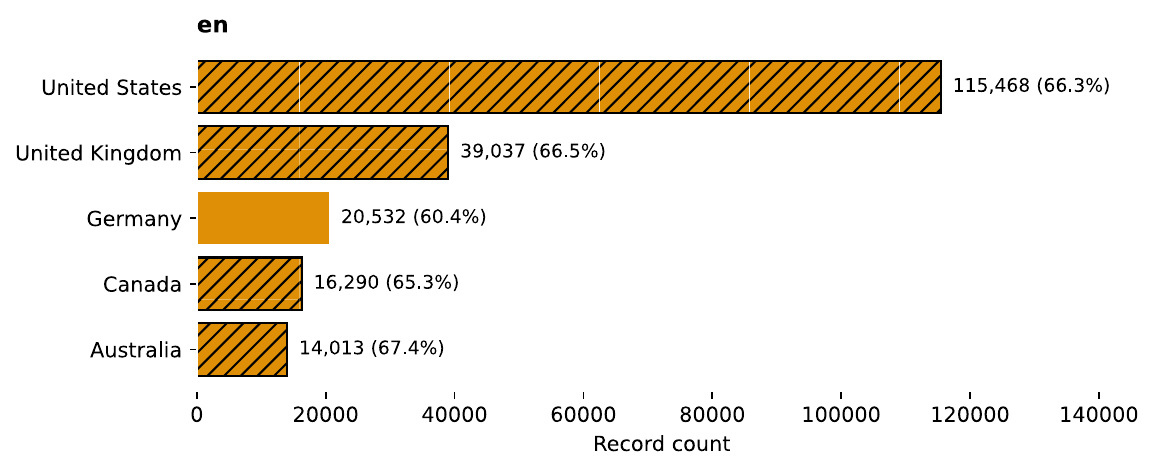}
    \label{fig:author-origin-en}
  }

  \vspace{0.5em}

  \subfloat[French Wikipedia]{%
    \includegraphics[width=0.48\textwidth]{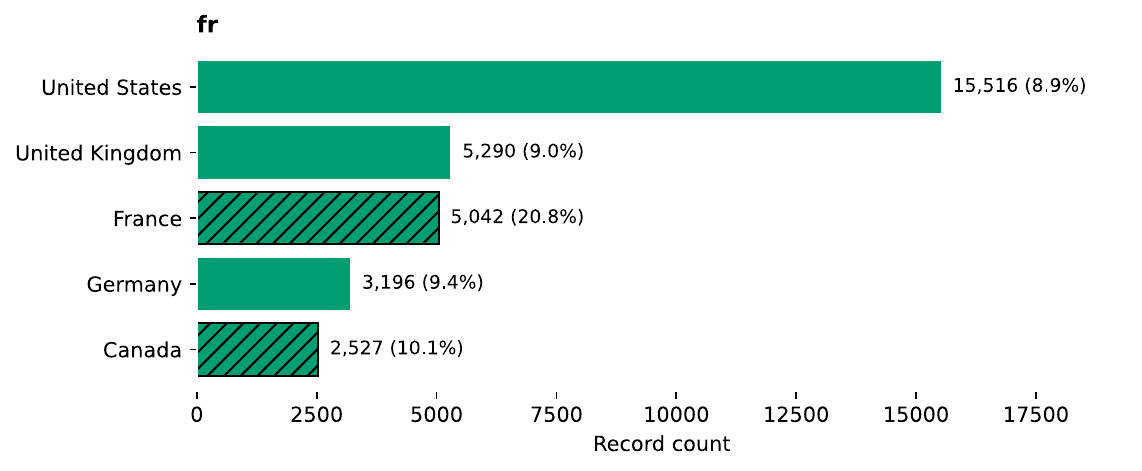}
    \label{fig:author-origin-fr}
  }
  \hfill
  \subfloat[Hebrew Wikipedia]{%
    \includegraphics[width=0.48\textwidth]{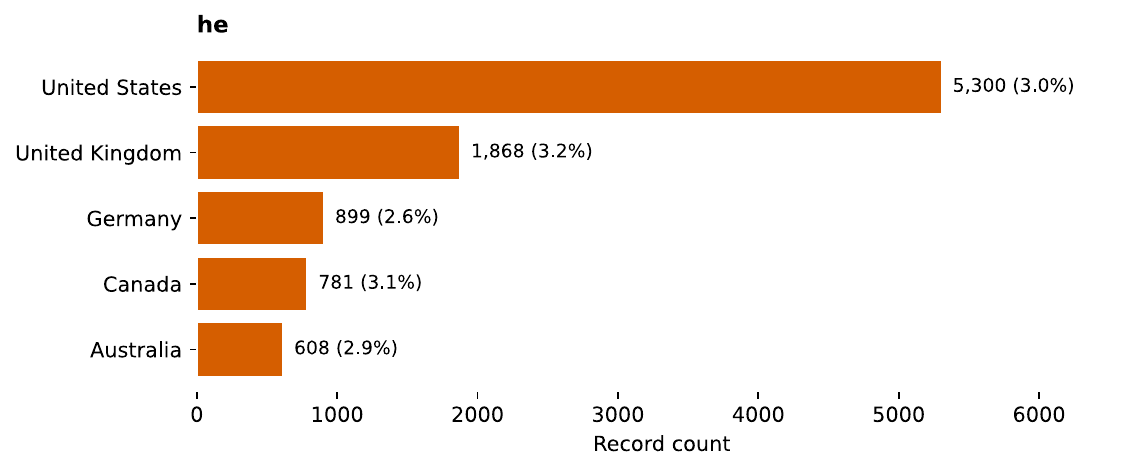}
    \label{fig:author-origin-he}
  }

  \vspace{0.5em}

  \subfloat[Japanese Wikipedia]{%
    \includegraphics[width=0.48\textwidth]{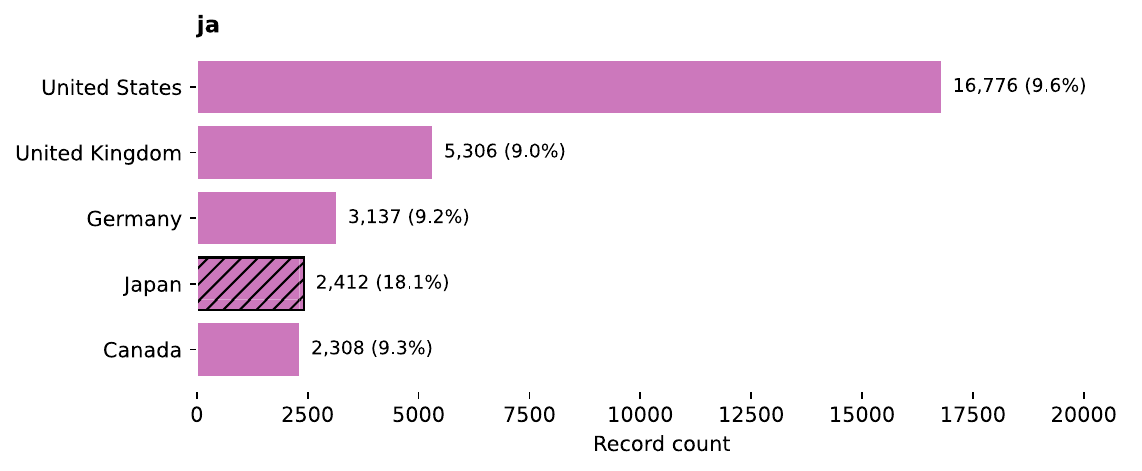}
    \label{fig:author-origin-ja}
  }
  \hfill
  \subfloat[Russian Wikipedia]{%
    \includegraphics[width=0.48\textwidth]{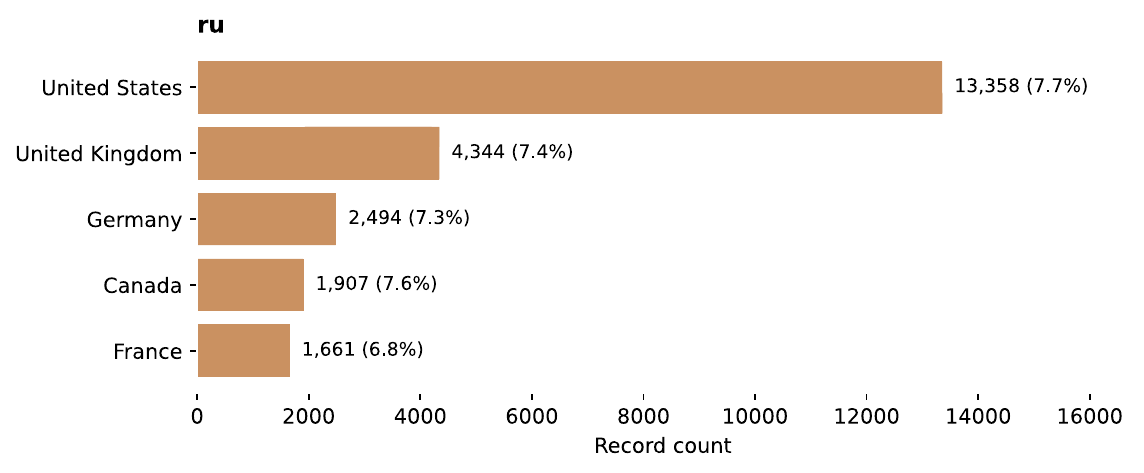}
    \label{fig:author-origin-ru}
  }
  \caption{Geographic origins of scholarly works referenced across the six Wikipedia language editions. Each panel shows the five most frequently represented countries based on authors' institutional affiliations (full counting: each represented country is counted once per work). Hatched bars indicate countries associated with the corresponding Wikipedia language. Bar labels give the number of referenced works and, in parentheses, the share of all works associated with that country across the six editions that appear in the given edition.}
  \label{fig:geo_origins}
\end{figure}

Previous research has shown that Wikipedia language editions reflect distinct geographic and cultural orientations, including forms of local or cultural ``self-focus'' \citep{HechtGergle2009, MiquelRibe2018, Samoilenko2016}. We hypothesized that such trends may extend beyond topical coverage itself to the scholarly sources used to support encyclopedic knowledge. To test this, we examined the geographic origins of referenced works using authors' institutional affiliations, applying full counting at the work--country level: each country represented among a work's affiliations received a count of one per work, regardless of how many authors were affiliated with it. Figure~\ref{fig:geo_origins} presents the five most frequently represented countries in each edition, highlighting countries associated with the corresponding Wikipedia language.

To distinguish absolute visibility from relative local preference, we examined both each country's rank by work count within an edition and its relative enrichment - defined here as the ratio of an edition's cross-edition share of a country's works (shown in parentheses in Figure~\ref{fig:geo_origins}) to that edition's baseline share of US-affiliated works.

In absolute terms, works associated with authors from the United States constituted the largest group in every corpus, while the United Kingdom generally ranked second (except in German Wikipedia, where Germany ranked higher); Germany and Canada also recurred among the five most represented countries. English Wikipedia accounted for roughly two-thirds of works across all major research systems, including the United States (66.3\%), United Kingdom (66.5\%), Canada (65.3\%), and Australia (67.4\%).

In relative terms, however, all five non-English editions exhibited comparable local-country enrichment. German Wikipedia accounted for 10.9\% of all Germany-affiliated works across the corpus compared with 4.4\% of US-affiliated works (a $2.5\times$ enrichment); French Wikipedia captured 20.8\% of France-affiliated works versus 8.9\% for the United States ($2.3\times$); and Japanese Wikipedia captured 18.1\% of Japan-affiliated works versus 9.6\% for the United States ($1.9\times$). Crucially, Hebrew and Russian Wikipedia showed a similar degree of relative local preference despite their corresponding countries falling outside the top five in absolute volume: Israel ranked 10th in Hebrew Wikipedia with 355 works, but this represented 6.19\% of all Israel-affiliated works across the six editions against a 3.0\% US baseline ($2.1\times$ enrichment). Likewise, Russia ranked 8th in Russian Wikipedia with 1,070 works, representing 13.79\% of all Russia-affiliated works against a 7.7\% US baseline ($1.8\times$ enrichment). Lower absolute rank in Hebrew and Russian Wikipedia therefore reflects the smaller scale of internationally indexed output from those national research systems rather than a weaker local sourcing preference.

\subsection{Institutional origins}
\begin{figure}[htbp]
  \centering
  \subfloat[]{%
    \includegraphics[width=0.85\textwidth]{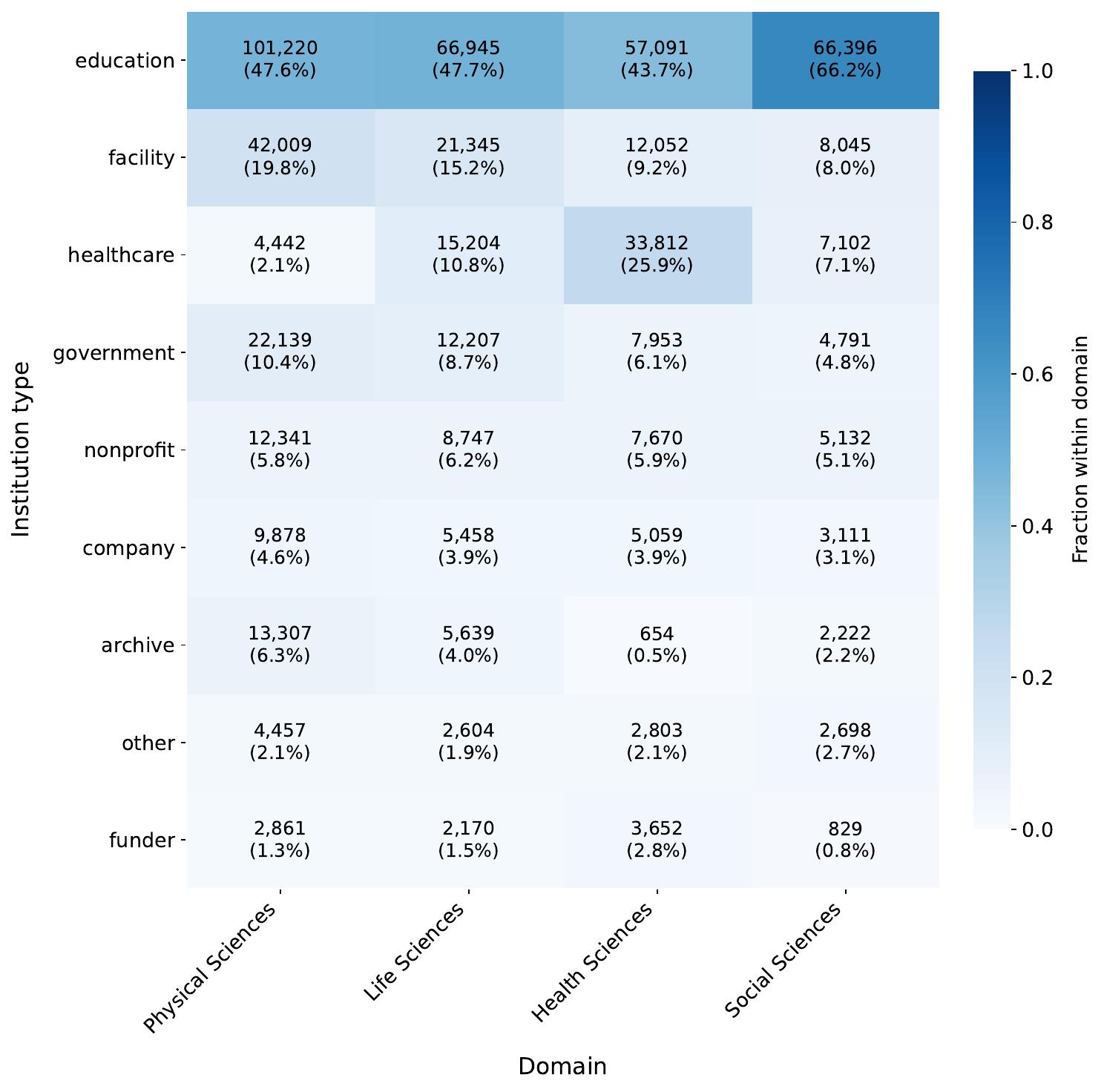}
    \label{fig:inst-domain-heatmap}
  }

  \vspace{0.8em}

  \subfloat[]{%
    \includegraphics[width=0.85\textwidth]{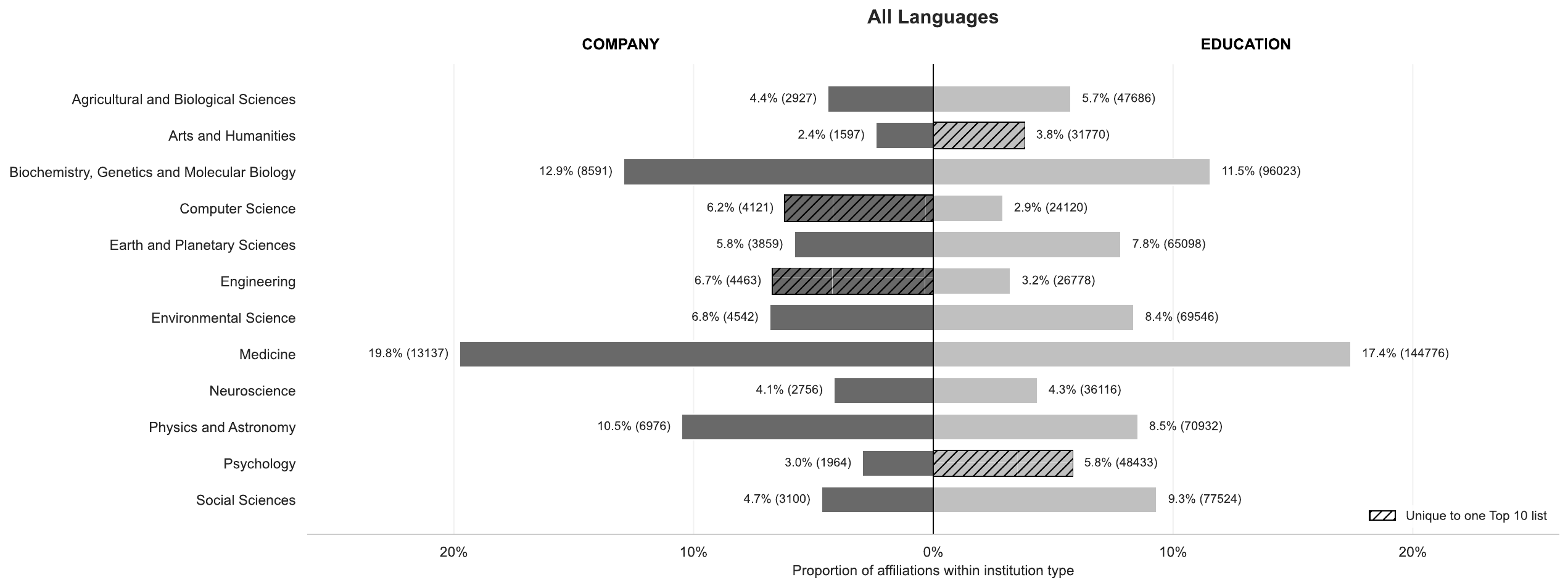}
    \label{fig:company-academy-all}
  }
  \caption{Institutional origins of referenced scholarly works. Top: distribution of referenced works by authors' institution type and OpenAlex research domain, normalized by domain (multi-affiliated works count once per institution type, totaling 584,045 across 480,569 references). Bottom: comparison of the most represented OpenAlex fields among educational and company affiliations across all editions. Bars show within-sector shares of affiliation occurrences (with absolute counts in parentheses; joint academic--commercial works contribute to both sectors); hatched bars mark fields appearing in the top ten of only one sector.}
  \label{fig:inst_origins}
\end{figure}

Following the geographic analysis, we examined the institutional affiliations of the authors of referenced works, comparing academic and commercial research. Figure~\ref{fig:inst_origins} (top) shows the distribution of referenced works across institution types and the four OpenAlex research domains. Educational institutions, primarily universities and colleges, constituted the largest group in all four domains.

The disciplinary composition of referenced works also varied across institution types (see supplementary material). Among works associated with companies, Physical Sciences represented the largest share (42\%), followed by Life Sciences (23\%), Health Sciences (22\%), and Social Sciences (13\%). Educational institutions showed a broader distribution, although Physical Sciences remained the largest category (35\%). Other institution types had more specialized profiles: healthcare institutions (e.g., Mayo Clinic, Massachusetts General Hospital) were concentrated in Health Sciences, while archives and museums (e.g., Natural History Museum London, Naturalis Biodiversity Center) were primarily associated with Physical Sciences.

At the field level, we compared the relative distribution of author affiliations within educational institutions and companies (Figure~\ref{fig:inst_origins}, bottom). Because counts reflect affiliation occurrences - and co-authored papers with both academic and commercial authors contribute to both sectors - universities still accounted for the majority of affiliations in absolute terms across every field. Within each sector's own distribution, however, Computer Science and Engineering were relatively more concentrated in company-associated research, whereas Psychology and the Arts and Humanities were more concentrated among educational affiliations. The supplementary material shows that this sectoral pattern held within individual editions: Computer Science was unique to the company top ten in five of six editions (all except Japanese), and Engineering followed the same pattern except in German, where Materials Science took its place. Relative concentration in educational affiliations was subtler: Arts and Humanities and Psychology appeared uniquely in the educational top ten in four of six editions, whereas in Hebrew and Russian Wikipedia the sectoral profiles overlapped more closely.

\section{Discussion}
In this work, we set out to examine whether Wikipedia language editions that cover the same topics ground them in the same science, and whose science each makes visible. Across 92,656 shared articles, the six editions were largely alike in structure but differed in content. Structurally, they relied on the same kinds of scholarly sources, led by research articles; on the same dominant research system, the United States; on the same institutional base, universities; and on the same prestige hierarchy of venues, headed by \emph{Nature}, \emph{Science}, and \emph{PNAS}, with only 16--20\% of cited works open access. In content, they differed in scale, in the specific works they cited, and in whose national research they made visible: all five non-English editions gave proportionally greater visibility to research from their corresponding countries relative to their overall reference share. The editions thus shared a common architecture of scientific authority but filled it with partly different science.

English Wikipedia had the largest and most highly cited scholarly reference base, in line with previous multilingual studies \citep{Kokash2026, Lewoniewski2017, Lewoniewski2023, Areia2026}. SciScore and the Wiki-$h$-index do not measure accuracy or veracity; they describe how extensively an article draws on identifiable scholarly literature and how prominent that literature is. Several mechanisms could explain the English lead: the dominance of English in research communication \citep{Ferguson2007}, which may lead scholars to contribute first to English Wikipedia - even as academic incentive structures continue to discourage active editing by university faculty who otherwise view Wikipedia as credible and useful \citep{Malik2025}; accumulation effects, whereby larger reference pools attract further scholarly citations; and the larger number of active WikiProjects in English, which coordinate sourcing within subject areas. We did not test these mechanisms, which call for qualitative analysis of revision histories and editor discussions. Disciplinary differences in both measures paralleled known differences in academic citation practices \citep{BornmannDaniel2007, Light2025}, suggesting that the citation cultures of academic fields persist when science moves into an encyclopedic setting.

Addressing an open question noted by \citet{Areia2026} regarding the balance of publication types across editions, source composition differed in degree rather than kind, with more reviews in Hebrew Wikipedia and more books and book chapters in German Wikipedia. The latter may reflect long-standing ties between language, national education systems, and scholarly publishing \citep{GordinTampakis2015}, although topic composition and OpenAlex coverage may also contribute. The concentration of references in a few prestigious venues, by contrast, was common to all editions: \emph{Nature}, \emph{Science}, and \emph{PNAS}, which are also central in English Wikipedia \citep{ArroyoMachado2020, YangColavizza2022ScienceMap}, led everywhere. Wikipedia thus appears to reproduce, and may amplify through cumulative advantage \citep{Barabasi1999, AlexiLazebnikRosenfeld2024}, the visibility hierarchy of scientific publishing, much as it has been shown to reproduce other social biases, for example in how women are represented and who gets to edit \citep{FordWajcman2017, Tripodi2023, Wagner2016}.

Against a common background led by research from the United States \citep{LeydesdorffWagner2009}, all five non-English editions - German, French, Japanese, Hebrew, and Russian - exhibited comparable relative local enrichment (approximately $1.8\times$--$2.5\times$ their baseline share). Self-focus has previously been described in the topics that Wikipedia editions cover \citep{HechtGergle2009, MiquelRibe2018}. Because our corpus contains only articles present in all six editions, our results show that it extends to the sources cited for the same topics across all tested language communities. While Israel and Russia did not enter the top five origins by absolute count in Hebrew and Russian Wikipedia, this reflects the smaller volume of internationally indexed output from those national research systems - and persistent indexing gaps for non-English and regional journals in major bibliographic databases \citep{Cespedes2025OpenAlex, Kim2026} - rather than a weaker local preference. The two French climate studies illustrate how such local selection can arise. Because the articles they support also exist in the other editions, topical relevance alone cannot explain why only French Wikipedia cited them. More likely explanations are the language in which they are written, which makes them accessible to French-speaking editors, or their propagation by a small number of editors; revision histories could distinguish between these.

Similarly, although \citet{Areia2026} highlighted open access as a potential driver of cross-language citation differences, only 16--20\% of cited works were open access across all six editions, despite evidence that open-access publications are more likely to reach Wikipedia \citep{Benjakob2022Covid, PooladianBorrego2016, YangWestColavizza2024OA}, an advantage that varies by field and institution \citep{Tattersall2022OA}. This share is below the roughly 28\% of DOI-indexed literature estimated to be openly available in 2018 \citep{Piwowar2018}, though comparable to an earlier estimate for English Wikipedia \citep{ArroyoMachado2020}. Wikipedia is open, but its scholarly references largely point to closed literature, possibly because much of its reference base predates the recent growth of open access; relating publication year to open-access status would test this. At the same time, this reliance on paywalled sources mirrors systemic barriers within academic publishing itself, where tenure incentives favoring prestigious subscription venues, unaffordable article processing charges, and unequal institutional privileges continue to limit open-access publishing, especially outside well-funded Western institutions \citep{AyeniLariviere2026}.

Environmental studies dominated the most widely reused works, led by a study of forest ecosystem integrity \citep{Grantham2020} cited in 135 articles across four editions, mostly country articles in which a single global measure can be reused. This contrasts with an earlier analysis in which gene collections and astronomy studies topped the list; the most-cited paper, a 2002 collection of human and mouse gene sequences, was referenced 4,702 times, almost entirely by articles on single genes or proteins \citep{Guglielmi2018}. The discrepancy probably reflects differences in design. The earlier analysis covered only English Wikipedia and counted every citation, whereas we counted each work once per article and restricted the corpus to articles present in all six editions, which is likely to exclude most single-gene and single-star articles. Astronomy catalogs nonetheless remained prominent in the French, Japanese, and Russian editions. Finally, universities dominated institutional origins, mirroring their share of internationally indexed research \citep{OECD2016Bibliometric, SavchenkoRosenfeld2024}, while company-associated research was concentrated in technology fields, consistent with the growing role of companies in computational and AI research \citep{FarberTampakis2024} and with long-standing differences between academic and industrial science \citep{SauermannStephan2013}.

For science communication research, these findings suggest that the evidence base communicators draw on is differentiated before any framing takes place. Because each edition is written by its own collaborative community, the patterns can be read as different communities' views into science on shared topics: which scientists and institutions appear authoritative depends partly on the language of the article. Yet shared sources do not guarantee shared claims, nor do different sources imply different knowledge. Establishing when knowledge remains the same across editions requires analysis of article content as well as references.

This study is not without limitations. First, the six languages represent a diverse but incomplete sample of Wikipedia. Second, the dataset contains only articles shared across all six language editions, enabling direct comparison but excluding language-specific articles and possibly underestimating cultural and geographic differences.
Book-based scholarship is incompletely captured since OpenAlex does not reliably distinguish academic books from general literature, affecting humanities and social-science coverage. Future work could incorporate additional sources such as Google Books and Crossref to improve book resolution \citep{Kokash2026}, expand language and article coverage, add a temporal dimension, and link references to revision histories for analyses of citation latency and sourcing changes over time \citep{Benjakob2018Clockwork, Benjakob2022Covid, Zagovora2022}. Limitations in OpenAlex metadata coverage across languages, publication types, institutions, and affiliations - alongside broader challenges facing multilingual and regional journals in international indexing infrastructures - should also be considered \citep{Culbert2025OpenAlex, Kim2026}.

Taken together, scientific referencing in multilingual Wikipedia was both global and language-specific. The editions shared a structure of scientific authority, anchored in universities, research from the United States, and a few prestigious and mostly closed-access venues, while differing in the particular works and national research they made visible. Multilingual Wikipedia thus does not simply transmit scientific knowledge; it filters that knowledge through linguistic, geographic, and institutional contexts, shaping whose science each language community makes visible.

\clearpage
\section*{Acknowledgments}
Not applicable.

\section*{Author Contributions}
\textbf{Arie Stoliarsky:} Conceptualization, Data curation, Formal analysis, Software, Visualization, Writing -- original draft. \\
\textbf{Rona Aviram:} Conceptualization, Supervision, Writing -- review \& editing. \\
\textbf{Teddy Lazebnik:} Methodology, Resources, Supervision, Writing -- review \& editing.

\section*{Statements and Declarations}

\subsection*{Ethical considerations}
Not applicable.

\subsection*{Consent to participate}
Not applicable.

\subsection*{Consent for publication}
Not applicable.

\subsection*{Declaration of conflicting interest}
The author(s) declared no potential conflicts of interest with respect to the research, authorship, and/or publication of this article.

\subsection*{Funding statement}
The authors received no financial support for the research, authorship, and/or publication of this article.

\subsection*{Data availability}
The dataset supporting the findings of this study is publicly available on Zenodo at \url{https://doi.org/10.5281/zenodo.20677668}.

\subsection*{Supplementary material}
Supplementary methods, figures, and tables are available from the authors upon request.

\subsection*{Declaration of generative AI use}
ChatGPT (GPT-5.6 Sol, OpenAI) and Claude (Claude Opus 5.5, Anthropic) were used to assist with language and editorial refinement, as well as debugging and refining analysis scripts. The authors independently designed the study, reviewed, tested, and verified all code, analytical outputs, manuscript content, and references, and take full responsibility for the integrity of the published work.

\clearpage
\bibliographystyle{SageH}
\bibliography{biblio}
\end{document}